\documentclass[twocol]{ametsocV6.2}
\usepackage{mathrsfs,physics}
\usepackage{booktabs,array,tabularx}
\usepackage[hidelinks,hypertexnames=false]{hyperref}

\makeatletter
\def\p@subsection{\thesection}
\newcommand{\appendixlabel}[2]{\begingroup\phantomsection\def\@currentlabel{#1}\label{#2}\endgroup}
\makeatother

\title{Basin-Scale Nonlinear Dynamics of Thermohaline Ocean Circulation.\\ Part II: Forecasting Tipping Points}

\authors{Conner W. Lester,\aff{a}\correspondingauthor{Conner W. Lester, lesterc@uncw.edu} Dylan E. McNamara,\aff{a} and Till J. W. Wagner\aff{b}}

\affiliation{\aff{a}{Department of Physics and Physical Oceanography, University of North Carolina Wilmington, Wilmington, North Carolina}\\
\aff{b}{Department of Atmospheric and Oceanic Sciences, University of Wisconsin--Madison, Madison, Wisconsin}}

\abstract{A potential collapse of the Atlantic thermohaline circulation has motivated the study of early-warning indicators to detect an approaching threshold. Yet these indicators---statistical as well as physics-based---have uncertain connections to the dynamics of the circulation and the associated tipping thresholds. Here we develop methods for forecasting tipping points from the basin-scale thermohaline flux balance (see Part~I), in which freshwater forcing is balanced by dissipative and advective salt transport. We derive constraints on this flux balance and its advective and dissipative contributions at generic saddle-node tipping points and cusps, where bistability vanishes. These constraints reveal that tipping requires advective transport to decrease fast enough to compensate for the increasing dissipative transport as salinity gradients increase with freshwater forcing. We approximate this advective response to close the flux balance and allow for predictions of the existence and location of the collapse (ON to OFF) and recovery (OFF to ON) tipping points. Two complementary methods are derived for forecasting both tipping points from a pre-collapse reference state. These forecasts are tested against freshwater-forcing bifurcations in the three-dimensional ocean model of Part~I across a range of surface thermal forcing and mixing parameters. The flux balance and its closures organize the thresholds for a wide range of parameters onto a common bifurcation diagram parameterized by the freshwater forcing and pre-collapse reference state, allowing these tipping points to be forecast. 
}

\begin{document}
\maketitle
\lhead{}

\sigstatement
The Atlantic overturning circulation may collapse as climate changes, but models disagree on if and when this will occur. Early-warning signs have shown limited predictive skill. Using the basin-scale flux balance between surface freshwater input and its redistribution by circulation and eddies (Part~I), we show that a tipping point occurs when the circulation's freshwater transport decreases as fast as eddy diffusion increases. With this constraint and an approximation for how the circulation weakens, we develop methods for forecasting tipping points from a pre-collapse state. In an idealized 3D ocean model, forecasts agree with simulated tipping points across a range of conditions. This approach may help constrain when such tipping points occur in more comprehensive models.

\section{Introduction}\label{sec:intro}

Large-scale thermohaline ocean circulation is a major feature of Earth's climate, transporting heat and salt between latitudes \citep{Rahmstorf2002,Weijer2019}. The possible collapse of the Atlantic thermohaline circulation under climate change is therefore of great concern \citep{Weijer2019,Dijkstra2026}. A hierarchy of models have worked to constrain the dynamics and possibility of such tipping \citep{DijkstraGhil2005,Weijer2019,Dijkstra2026}. General circulation models (GCMs) notably attempt to simulate the detailed physics of ocean circulation to better constrain whether and when tipping will occur \citep[e.g.,][]{Hawkins2011,vanWestenDijkstra2023}. However, thermohaline circulation responses to climate forcing and associated tipping thresholds vary widely across models \citep[e.g.,][]{Jackson2023}. Changes in how a model treats atmospheric forcing and coupling, mixing, and eddy transport can shift these thresholds and alter the range or even existence of bistability \citep{Prange2003,HofmannRahmstorf2009,Dijkstra2007,vanWesten2025Eddying}. The sensitivity and diversity of these results complicate their interpretation and the assessment of tipping risk. 

Alongside the model hierarchy studies apply early-warning indicators that use diagnostics of the thermohaline-ocean state, such as trends and fluctuations in the Atlantic meridional overturning circulation (AMOC) strength, to suggest whether and when tipping may occur \citep{Caesar2018,HeldKleinen2004,Boers2021,Dijkstra2026}. North Atlantic sea-surface cooling is one such indicator that has been interpreted as a fingerprint of a weakening AMOC \citep{Caesar2018}, although both this weakening \citep{Terhaar2025} and the link between sea-surface temperature and circulation dynamics \citep{McNamara2026} remain disputed. However, even if weakening is occurring, a weakening circulation alone lacks the dynamical information needed to tell whether tipping is possible or how far away a threshold is. For example, in our companion paper \citep[hereafter Part~I]{LesterPart1}, we find that states with similar overturning strengths can lie at different distances from tipping and respond differently to forcing changes. 

Critical slowing down (CSD) presents an early-warning framework that uses statistical indicators based on the generic dynamics near a saddle-node bifurcation. As a tipping point is approached, the system recovers more slowly from perturbations, so the variance and autocorrelation of fluctuations in a critical state variable increase \citep{Scheffer2009}. CSD has been used to suggest that the present AMOC is on a tipping course, and even to predict a range of times when tipping is expected to occur \citep{DitlevsenDitlevsen2023}. However, CSD-based early warnings for complex climate systems such as thermohaline circulation carry large uncertainties in predicted tipping times \citep{BenYami2024}, observables used for CSD statistics may not preserve the systems critical dynamics \citep{McNamara2026}, it can give false alarms when the circulation is monostable \citep{zimmerman2025slowed}, and CSD in general can fail to track stability changes in even low-dimensional dynamical systems \citep{williams2021variations}.

A physics-based early-warning indicator for thermohaline tipping in the Atlantic has been proposed from freshwater conservation: the freshwater transported into the Atlantic by the overturning circulation at its southern boundary, often denoted $F_{\rm ov}$ \citep{Rahmstorf1996,deVriesWeber2005}. This indicator is dynamically linked to the salt-advection feedback used to explain why thermohaline tipping occurs \citep[see Part~I;][]{Stommel1961,Rahmstorf1996}. When the overturning exports freshwater through the southern boundary, a weakening circulation tends to freshen the basin further and cause more weakening. This feedback idea, together with several GCM experiments, suggest that when the overturning exports freshwater from the basin as a whole, the circulation is in a bistable regime \citep{Dijkstra2007,Hawkins2011}. In this regime, large enough perturbations \citep[e.g.,][]{Liu2014,Soons2025} may push the circulation from its ON state to an alternative OFF state. A minimum in $F_{\rm ov}$ has also been proposed as a physics-based signal that collapse is approaching \citep{vanWesten2024,Vanderborght2025}. While $F_{\rm ov}$ is a physical and tested indicator, it suggests only whether tipping is possible or, shortly before collapse, imminent. Thus, current early-warning indicators may signal that the system is approaching a tipping point, but they provide limited information about where the tipping thresholds lie. 

\begin{figure}[t!]
\centering
\includegraphics[width=\columnwidth]{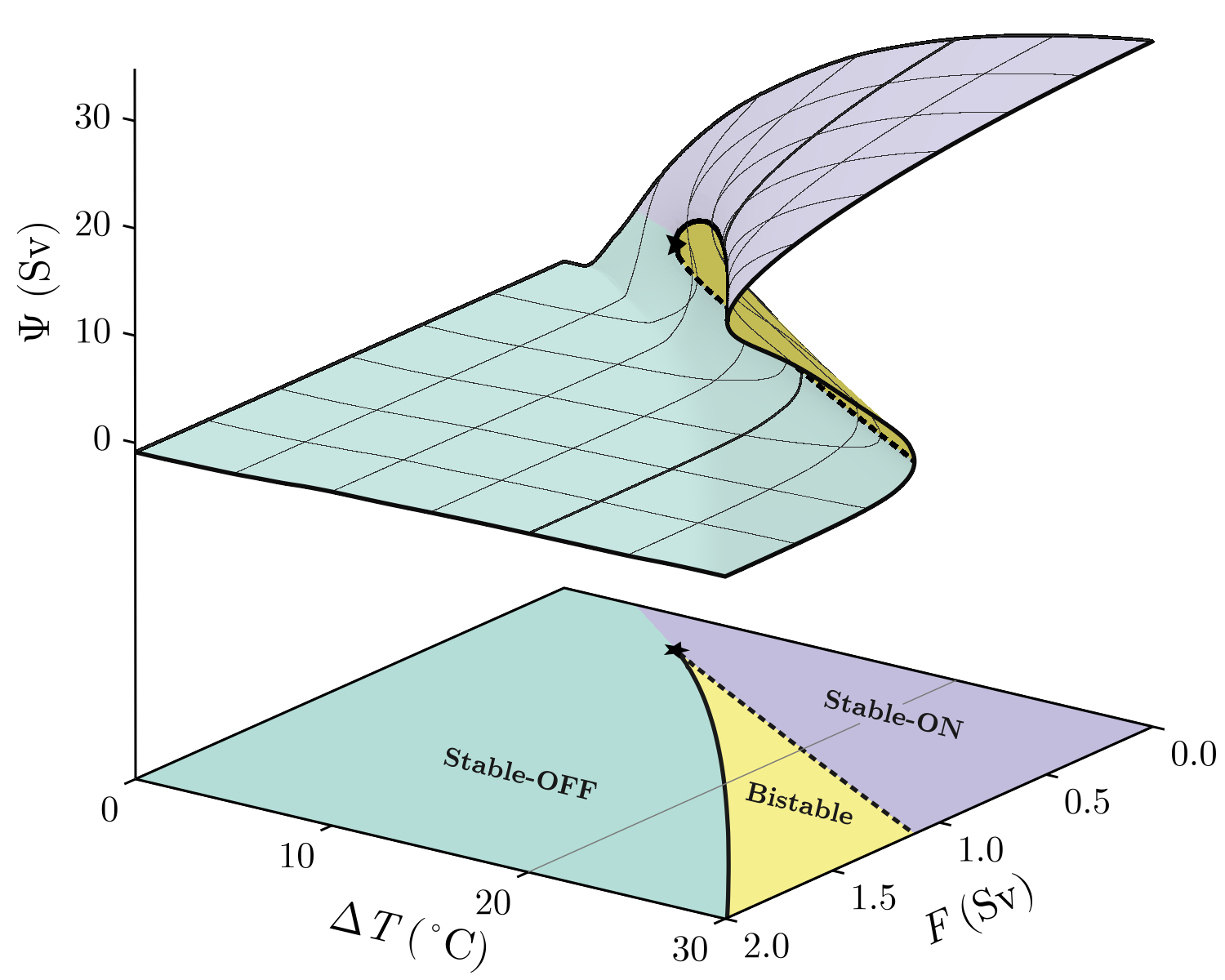}
\caption{Coupled surface freshwater--thermal forcing bifurcation simulations and cusp-catastrophe manifold. The MOC amplitude $\Psi$ is shown against total freshwater forcing \(F\) and imposed equator-to-pole temperature contrast \(\Delta T\). $\Psi$ is measured by the zonally integrated meridional streamfunction at 1000-m depth and $57.5^\circ$N. Purple, yellow, and green on the surface denote the ON, intermediate saddle, and OFF portions of the manifolds, respectively. The solid and dashed black curves trace the collapse and recovery saddle nodes, and the star ($\star$) marks the cusp. Their projection bounds the yellow bistable region on the \((F,\Delta T)\)-plane where ON and OFF states coexist. Below the cusp at $\Delta T\lesssim 8\,{}^\circ\mathrm{C}$, the system has no bistability. The default simulation (Table~\ref{tab: parameter ensemble}) corresponds to the $\Delta T=20\,{}^\circ\mathrm{C}$ contour (thick manifold grid line and thin gray projection).}
\label{fig1}
\end{figure}

Here in Part~II of this work, we use the basin-scale constraints on the thermohaline ocean state derived in Part~I to develop methods for forecasting thermohaline circulation tipping points. From continuous tracer conservation, Part~I derives the equilibrium tracer flux balance between imposed surface forcing and the dissipative and advective transports of heat and salt. The dissipative transport component is linked to a basin-scale tracer gradient and the ratio of advective to dissipative transport represents a transport efficiency as a measure of circulation strength. Part~I also identifies a characteristic forcing scale that tends to minimize buoyancy-driven circulation and selects the onset of bistability around the recovery tipping point (section~\ref{sec: framework}). This work builds on Part~I by deriving constraints on the basin-scale flux balance at the saddle-node folds where tipping occurs and at cusps where bistability vanishes (section~\ref{sec:constraints}). We combine these constraints with an approximate closure for how the transport efficiency responds to changes in large-scale gradients. This closure allows the flux balance to forecast whether bistability exists and, if so, both the collapse and recovery tipping points. These forecasts are parameterized solely from information obtained at an ON-branch reference state prior to collapse. 
We develop two complementary methods for forecasting tipping from the pre-collapse reference state (section~\ref{sec:forecasts}): a local method which uses the reference state and its local response to a small change in forcing; and a globally constrained method which replaces that response with the conductive forcing scale that sets the tipping threshold at the cusp. We test both methods against freshwater-forcing bifurcations in the three-dimensional ocean-basin model of Part~I across a range of surface thermal forcing and mixing parameters (section~\ref{sec:prediction_tests}). The simulated existence and location of tipping thresholds vary widely across the parameter ranges, yet this variability collapses onto common relations when expressed through the flux balance. In section~\ref{sec:discussion}, we argue that the forecasts' agreement with our simulations motivates future tests of the flux balance framework and its closures in more complex models, including GCMs.

\section{Flux balance framework}\label{sec: framework}

The tipping behavior we wish to constrain includes a cusp catastrophe: where two saddle-node fold bifurcations that bound a region of bistability meet at a cusp point, beyond which no folds exist \citep{Arnold1984,Kuznetsov1998}. Related bistable bifurcation structures occur across the thermohaline model hierarchy, from box models and two-dimensional convection models to three-dimensional ocean models and coupled GCMs \citep{Cessi1994,ThualMcWilliams1992,CessiYoung1992, DijkstraWeijer2005,vanWestenDijkstra2023}. Figure~\ref{fig1} illustrates this cusp-catastrophe geometry in simulations with the three-dimensional rotating basin model of Part~I (described at the end of this section). The figure shows the equilibrium meridional overturning circulation (MOC) strength $\Psi$ as a function of the total freshwater forcing $F$ and the meridional atmospheric temperature contrast $\Delta T$. Each constant-$\Delta T$ contour of the manifold is a freshwater-forcing bifurcation branch, along which the collapse fold $F_+$ and the recovery fold $F_-$ mark the tipping points. Projected onto the $(F,\Delta T)$-plane, the fold curves bound the bistable region where ON and OFF equilibria coexist. The hysteresis width $F_+-F_->0$ scales with $\Delta T$, narrowing as $\Delta T$ decreases until the collapse and recovery folds meet at a cusp (marked by $\star$ near $\Delta T\simeq8^\circ$C). At the cusp $F_+-F_-=0$ and bistability vanishes. Our aim is to derive forecasting methods for this bifurcation geometry and test our methods against simulated freshwater-forcing bifurcations across a range of parameters such as $\Delta T$. Forecasting the folds will require knowledge of an ON state before collapse and constraints on how the system responds as the forcing changes from that point. This means knowing what the basin-scale transport must do for folds to exist and to merge at a cusp (section~\ref{sec:constraints}), and what information available before tipping can locate those tipping points (section~\ref{sec:forecasts}). Both questions can be addressed through the flux balance derived in Part~I, which we summarize next.

 The basin-scale flux balance of Part~I is derived for temperature $T$ and salinity $S$ from continuous tracer conservation. In steady state, this can be expressed as a local flux balance for the tracer field \(X\in\{T,S\}\),
\begin{equation}\label{eq: local flux balance}
  \mathcal F= \mathcal DX +\mathcal A(b)X,
\end{equation}
where \(\mathcal F\) is the surface forcing, \(\mathcal D\) is the dissipation operator (here, eddy diffusion and, for temperature, surface restoring), and \(\mathcal A(b)\) is the advection operator associated with the buoyancy-driven circulation \(\bm u(b)\), where buoyancy is $b=T-S$, expressed as the nondimensional impacts on density by temperature and salinity. In Part~I, we project this balance onto the conductive state $X_c=Fe_c$ which represents the field that the surface forcing would maintain by dissipation alone (i.e., zero advection). This field satisfies $\mathcal F= \mathcal DX_c$, where $F=\langle e_c,\mathcal F\rangle$ is the surface-forcing amplitude, and the conductive pattern $e_c$ is normalized as $\langle e_c,e_c\rangle_{\mathcal D}=1$ in the dissipation-weighted inner product $\langle f,g\rangle_{\mathcal D}=\langle f,\mathcal D g\rangle$, where $\langle\cdot,\cdot\rangle$ is the domain-volume average. Projecting Eq.~\eqref{eq: local flux balance} onto the conductive pattern $e_c$ gives the basin-scale flux balance
\begin{equation}\label{eq: flux balance}
F=J_{\rm diss}+J_{\rm adv}=G\left(1+q^2\right),
\end{equation}
in which the imposed surface flux is balanced by dissipative and advective tracer transport across contours of the conductive field. The dissipative transport $J_{\rm diss}=G=\langle e_c,X\rangle_{\mathcal D}$ is interpreted as a large-scale tracer gradient aligned with the conductive pattern, and $q^2=J_{\rm adv}/J_{\rm diss}$ defines the transport efficiency $q$, which measures advective relative to dissipative transport. Equation~\eqref{eq: flux balance} holds for any steady state and requires no closure for the circulation---that is, the buoyancy-coupled circulation remains implicit. Using the tracer variance balance by taking the inner product of Eq.~\eqref{eq: local flux balance} with $X$, Part~I also shows that $q=\|X_c-X\|_{\mathcal D}/\|X\|_{\mathcal D}$, with $\|f\|^2_{\mathcal D}=\langle f,f\rangle_{\mathcal D}$, measures the circulation-induced displacement of the tracer field from its conductive state, connecting the flux balance to a fixed-flux Nusselt number, $\text{Nu}\equiv1+q^2$. This is analogous to the Nusselt number used in horizontal convection \citep{Rocha2020}. For weak circulation, $q\to0$ and the tracer gradient scale approaches its conductive value, $G\to F$, as does the realized field $X\to X_c$. As advection carries a larger share of the forcing, the same flux $F$ is maintained by a smaller gradient $G=F/(1+q^2)$, and $X$ forms more complex boundary layer structure. How $q(G)$ responds as $G$ changes along a branch therefore determines whether tipping points can occur in the flux balance $F(G)$ [Eq.~\eqref{eq: flux balance}] and is the closure problem we constrain and approximate in section~\ref{sec:constraints}.

Closing the thermohaline system in terms of basin-scale variables requires accounting for how circulation changes the tracer fields and how their spatial structure feeds back on the buoyancy-driven flow \(\bm u(b)\). For a given buoyancy-flow coupling, the equilibrium states must satisfy the temperature and salinity flux balances together. Taking \(G_T,G_S\) as local coordinates for these equilibria, the coupled system can be written as
\begin{equation}\label{eq: coupled flux balance}
\begin{pmatrix}
F_T\\[.5em]
F_S
\end{pmatrix}
=
\begin{pmatrix}
G_T\left[1+q_T^2(G_T,G_S)\right]\\[.5em]
G_S\left[1+q_S^2(G_T,G_S)\right]
\end{pmatrix}.
\end{equation}
The functions \(q_T(G_T,G_S)\) and \(q_S(G_T,G_S)\) implicitly retain the coupling of the buoyancy-driven circulation: a change in either tracer gradient changes the flow that transports both tracers. Allowing both forcing amplitudes to vary gives a two-dimensional equilibrium manifold, such as that in Fig.~\ref{fig1}, where the temperature contrast sets the thermal forcing ($\Delta T\propto F_T$ at fixed restoring). This two-forcing description may be relevant under a warming climate, where variations in both heat and freshwater input change tipping point locations compared to a scenario in which one forcing is held fixed \citep{WilleitGanopolski2024}. Without loss of generality we consider this two-forcing manifold along contours of constant temperature forcing $F_T$ and focus on freshwater-forcing bifurcations expressed through varying $F_S=F$. We retain the general notation $F=G(1+q^2)$ for the salinity flux balance along $F_T$-contours (as in Part~I). 

Freshwater-forcing bifurcation simulations in Part~I show that, for the salinity flux balance, the collapse fold $F_+$ tends to be advection dominated ($q^2=J_{\rm adv}/J_{\rm diss}>1$), whereas the recovery fold $F_-$, 
tends to be dissipation dominated ($q^2<1$). Part~I links this asymmetry to the opposing effects of temperature and salinity on the buoyancy-driven flow through the conductive (no-flow) buoyancy field $b_c=T_c-Fe_c^S$. The conductive forcing scale
\begin{equation}\label{eq: Fc definition}
F_c=\langle e_c^S,T_c\rangle_{\mathcal D_S}
\end{equation}
is the forcing that minimizes the dissipation-weighted magnitude of $b_c$. The conductive buoyancy contrast is temperature dominated for $F<F_c$ and salinity dominated for $F>F_c$. Near $F_c$, the conductive temperature and salinity fields nearly cancel, leaving weak buoyancy gradients that can sustain only a weak buoyancy-driven circulation. As a result, we estimate in Part~I that the recovery threshold is located at $F_-\sim F_c$, a connection between conductive forcing scales and the onset of bistability that also appears in earlier models \citep{CessiYoung1992,Cessi1994,Longworth2005,ThualMcWilliams1992}. Unlike the tipping thresholds $F_\pm$, $F_c$ requires no nonlinear equilibrium solution: it is set by the surface forcing and mixing through the linear conductive problem, and is therefore available before tipping. For a forcing anomaly whose pattern differs from the background forcing, as is the case in many hosing experiments, Part~I (appendix~B) gives the analogous compensation scale. This forcing scale is used below to constrain the flux balance and transport response around the cusp.

The tipping point forecasting methods derived below are tested against freshwater-forcing bifurcations simulated with the three-dimensional Boussinesq model described in Part~I, section~3, which represents an idealized single-hemisphere North Atlantic. The rotating basin has a flat bottom at 4-km depth, extends from $20^\circ$ to $70^\circ$N, and has a zonal width equivalent to $60^\circ$ longitude. The velocity is diagnosed from the instantaneous buoyancy field and an imposed zonal wind stress through a basin-interior geostrophic balance with eddy-diffusion and Rayleigh-drag corrections \citep[e.g.,][]{Huck1999}, so the flow $\bm u(b)$ adjusts quasi-steadily to the buoyancy field. Surface temperature is restored toward an atmospheric cosine profile with meridional contrast $\Delta T$ and restoring time per unit depth $\gamma_T^{-1}$, while a freshwater flux cosine profile is imposed. We report the total freshwater forcing $F$ as the corresponding freshwater input to the northern half of the basin in sverdrups (1~Sv~$\equiv$~$10^6$~m$^3$~s$^{-1}$). For each parameter set, steady-state continuation in $F$ traces the stable and unstable equilibrium branches. To test the forecasts across different circulation and tracer structures, we repeat the continuation while varying $\Delta T$, $\gamma_T^{-1}$, and the horizontal and vertical viscosity/diffusivity $\nu_h$ and $\nu_v$ one at a time about their default values, with the wind stress amplitude fixed at $\tau_0=0.1$~N~m$^{-2}$ (Table~\ref{tab: parameter ensemble}). The explored values lie in the range of typical coarse-resolution tracer diffusivities and momentum viscosities \citep[e.g.,][]{Huck1999,Arzel2006,Dijkstra2007,WolfeCessi2014}, though some models use lower viscosities that produce thinner boundary layers than we can resolve at our working resolution. The simulated branches span regimes from strong circulation with wide bistability, to weak circulation with narrow bistability, to no bistability at all (as in Fig.~\ref{fig1}). 

\begin{table}[tb]
\centering
\caption{Parameter ensemble used to test the forecasts. Each parameter is varied one at a time about the default simulation of Part~I, with wind stress amplitude fixed at $\tau_0=0.1\,\mathrm{N\,m^{-2}}$.}
\label{tab: parameter ensemble}
\small
\setlength{\tabcolsep}{3pt}
\renewcommand{\arraystretch}{1.15}
\begin{tabularx}{\columnwidth}{@{}>{\raggedright\arraybackslash}Xcc@{}}
\toprule
Parameter & Default & Range  \\
\midrule
Temperature contrast $\Delta T$ ($^\circ$C) & 20 & 5--30  \\
Restoring time per unit depth $\gamma_T^{-1}$ (day~m$^{-1}$) & 2 & 1--8 \\
Horizontal viscosity/diffusivity $\nu_h$ ($10^{3}$~m$^2$~s$^{-1}$) & 5 & 3--10  \\
Vertical viscosity/diffusivity $\nu_v$ ($10^{-4}$~m$^2$~s$^{-1}$) & 5 & 2.5--10 \\
\bottomrule
\end{tabularx}
\end{table}

\section{Flux balance constraints at folds and cusps}\label{sec:constraints}

The flux balance [Eq.~\eqref{eq: flux balance}] holds at every equilibrium, but whether and where a branch folds depends on how the transport efficiency $q(G)$ responds as the large-scale gradient changes. Before assuming any form for this response, we derive the constraints that the flux balance places on it at a fold and at the cusp. Together with the simulations, these constraints motivate an approximation for $q(G)$ that we use to forecast the folds in section~\ref{sec:forecasts}.

\begin{figure*}[t!]
\centering
\includegraphics[width=.75\textwidth]{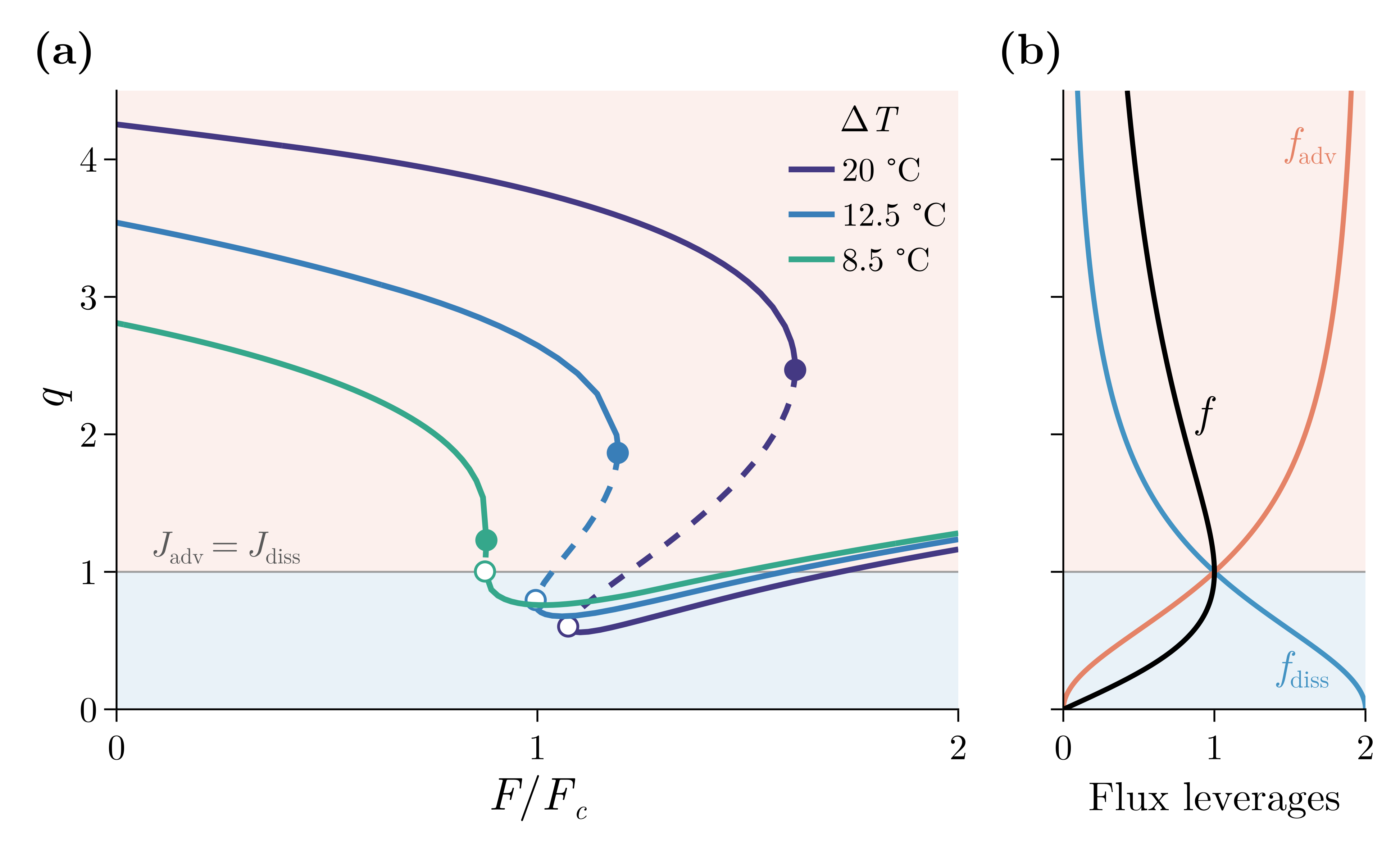}
\caption{Haline transport efficiency along freshwater-forcing bifurcation branches and the flux leverages. (a) Transport efficiency $q$ against freshwater forcing $F/F_c$ for $\Delta T=8.5$, 12.5, and $20\,^\circ$C (representing select contours of Fig.~\ref{fig1}). Solid and dashed curves show stable and unstable equilibria, with filled and open circles marking the collapse $F_+$ and recovery $F_-$ folds. Red and blue shading mark advection-dominated ($q>1$, $J_{\rm adv}>J_{\rm diss}$) and dissipation-dominated ($q<1$, $J_{\rm adv}<J_{\rm diss}$) transport, separated by $J_{\rm adv}=J_{\rm diss}$ at $q=1$. Collapse folds lie in the advection-dominated regime and recovery folds near or below $q=1$ in the dissipation-dominated regime. (b) Flux leverages $f_{\rm adv}$, $f_{\rm diss}$, and $f$ [Eqs.~\eqref{eq: f_diss, f_adv} and \eqref{eq: f}] as functions of $q$ on the same vertical axis. All three equal 1 at $q=1$, where $f$ reaches its maximum; $f_{\rm adv}\rightarrow2$ for $q\gg1$ and $f_{\rm diss}\rightarrow2$ for $q\ll1$.}
\label{fig2}
\end{figure*}

We work along contours with $F_S$ varying at fixed $F_T$, as in the simulated freshwater-forcing bifurcations. Although thermal forcing is fixed, the temperature field and its effect on circulation do in general change along each contour. These changes remain implicit in the salinity transport efficiency $q(G)$, so all derivatives along the branch include the coupled adjustment of both tracer fields. Along each simulated branch, $G$ increases monotonically from the ON state through the collapse fold to the recovery fold, so $G$ labels the equilibria even where the branch turns back in $F$. Beyond the recovery fold, the OFF branch constitutes a different circulation regime, in which $G$ stops increasing and $q(G)$ takes a different form (e.g., Part~I, Figs.~2 and~5). We therefore restrict our analysis to the part of each branch between the ON state and the recovery fold, which contains both folds.

\subsection{Transport response at a fold}\label{sec:fold}

For the salinity flux balance, low freshwater forcing gives small salinity gradients, and the circulation can occupy a strong thermally driven ON state. As $F$ increases along the ON branch, the increasing salinity gradient $G$ opposes the thermal buoyancy driving, and the transport efficiency $q(G)$ decreases (Fig.~\ref{fig2}a). The dissipative transport $J_{\rm diss}=G$ increases with the gradient, whereas the advective transport $J_{\rm adv}=Gq^2$ is increased by the larger gradient and reduced by the lower efficiency. Flux conservation relates these transport changes to a change in forcing along the branch,
\begin{equation}\label{eq: dF}
\dd F=\dd J_{\rm diss}+\dd J_{\rm adv}.
\end{equation}
At a fold, the equilibrium branch turns back in the forcing $F$, so the forcing is stationary at the fold point, $\dd F=0$, while the equilibrium state continues to vary (e.g., Fig.~\ref{fig2}a). Thus, at a fold the flux balance requires $\dd J_{\rm adv}=-\dd J_{\rm diss}$: the increase in dissipative transport $\dd J_{\rm diss}=\dd G$ associated with an increase in the large-scale gradient is compensated by reduced advective transport. This requires the efficiency $q(G)$ to decrease fast enough so that advective transport decreases as fast as dissipative transport increases. Folds therefore depend on the dynamical response of the circulation to the increasing large-scale salinity gradient.

To quantify how fast the efficiency must decrease, we write Eq.~\eqref{eq: dF} in fractional form $\dd F/F=\dd\ln F$,
\begin{equation}\label{eq: dlnF(J's)}
\dd\ln F=\frac{J_{\rm diss}}{F}\,\dd\ln J_{\rm diss}+\frac{J_{\rm adv}}{F}\,\dd\ln J_{\rm adv},
\end{equation}
where each fractional flux change is weighted by its contribution to the total flux. These weights depend only on the transport efficiency $q$. Relative to the mean flux $(J_{\rm diss}+J_{\rm adv})/2=F/2$, they are
\begin{equation}\label{eq: f_diss, f_adv}
f_{\rm diss}=\frac{J_{\rm diss}}{F/2}=\frac{2}{1+q^2},\quad f_{\rm adv}=\frac{J_{\rm adv}}{F/2}=\frac{2q^2}{1+q^2},
\end{equation}
which are equal, $f_{\rm diss}=f_{\rm adv}=1$, when the fluxes balance at $q=1$. Their geometric mean defines the joint advective-dissipative flux ``leverage''
\begin{equation}\label{eq: f}
f=\sqrt{f_{\rm diss}f_{\rm adv}}=\frac{2q}{1+q^2}=\left.\frac{\partial\ln F}{\partial q}\right|_G,
\end{equation}
which measures how strongly a change in transport efficiency $q$ changes the total transport $F=J_{\rm diss}+J_{\rm adv}$ at fixed gradient. Because $f$ is also the ratio of the geometric mean flux $\sqrt{J_{\rm diss}J_{\rm adv}}$ to the arithmetic mean flux $F/2$, it has a maximum $f(1)=1$ when $J_{\rm diss}=J_{\rm adv}$ and vanishes as either flux vanishes (Fig.~\ref{fig2}b). At fixed gradient, a change in $q$ alters only the advective transport $J_{\rm adv}=Gq^2$. When advection is weak ($q\ll1$), $J_{\rm adv}$ is only a small part of $F$, and the flux response $\dd\ln F=f\dd q\simeq2q\,\dd q$ is small [Eq.~\eqref{eq: f}]. When advection dominates ($q\gg1$), $F\simeq J_{\rm adv}=Gq^2$, and $\dd\ln F=f\dd q\simeq2\,\dd q/q$ is small because $\dd q$ is a small fraction of $q$ itself. Thus equal dissipative and advective transport has maximal leverage and identifies $q=1$ as a distinguished transport efficiency.

Substituting $J_{\rm diss}=G$ and $J_{\rm adv}=Gq^2$ into Eq.~\eqref{eq: dlnF(J's)} gives the fractional forcing slope along the branch in three equivalent forms: 
\begin{align}\label{eq: dlnF}
  \frac{\dd\ln F}{\dd \ln G}
  &=1 + f\,\frac{\dd q}{\dd \ln G}\nonumber\\
  &=1 + f_{\rm adv}\,\frac{\dd \ln q}{\dd \ln G}\nonumber\\
  &=1 + \tfrac12f_{\rm diss}\,\frac{\dd q^2}{\dd \ln G}.
\end{align}
In each form, the first term is the fractional increase in forcing due to the gradient alone, since both transport components scale with $G$ at fixed $q$, and the second term is the contribution of the efficiency response, measured in $q$, $\ln q$, or $q^2$. At a fold, $\dd\ln F/\dd\ln G=0$, so the efficiency response must offset the gradient term. The first form shows that this requires $-\dd q/\dd\ln G=1/f(q)\geq1$, with the smallest efficiency response required at $q=1$, where the leverage is maximal.

The fold condition $\dd J_{\rm adv}=-\dd J_{\rm diss}$ also sets how strongly the advective transport must respond to the gradient, $\dd\ln J_{\rm adv}/\dd\ln G=-J_{\rm diss}/J_{\rm adv}=-1/q^2$, which depends on the transport regime. In each regime, one form of Eq.~\eqref{eq: dlnF} is simplest because its weight is nearly constant (Fig.~\ref{fig2}b). When advection dominates ($q\gg1$, so $J_{\rm adv}\gg J_{\rm diss}$), $f_{\rm adv}\rightarrow2$, and the $\ln q$ form requires $-\dd\ln q/\dd\ln G\simeq1/2$ at a fold. The advective transport then barely changes at the fold ($\dd\ln J_{\rm adv}/\dd\ln G=1+2\,\dd\ln q/\dd\ln G\simeq0$), so tipping occurs approximately where $F\simeq J_{\rm adv}=Gq^2(G)$ stops increasing with the gradient. When the transports balance ($q\simeq1$, so $J_{\rm adv}\simeq J_{\rm diss}$), $f\simeq1$, and the $q$ form requires $-\dd q/\dd\ln G\simeq1$, the smallest efficiency response at any fold. The advective transport then decreases at the same fractional rate as the dissipative transport increases ($\dd\ln J_{\rm adv}/\dd\ln G=1+2q^{-1}\,\dd q/\dd\ln G\simeq-1$); we use this regime at the cusp in section~\ref{sec:cusp}. When dissipation dominates ($q\ll1$, so $J_{\rm adv}\ll J_{\rm diss}$), $f_{\rm diss}\rightarrow2$, and the $q^2$ form requires $-\dd q^2/\dd\ln G\simeq1$. Which represents a large fractional response in advective transport at a dissipation-dominant fold ($\dd\ln J_{\rm adv}/\dd\ln G=1+q^{-2}\,\dd q^2/\dd\ln G\simeq1-q^{-2}\ll0$). Thus a dissipation-dominant ocean state with vanishing circulation is prone to tipping from the exceedingly sensitive advective response to changes in $G\simeq F$.

These constraints describe how the transport response $q(G)$ can produce folds in the flux balance, $F(G)=G\left(1+q^2(G)\right)$. Fold bifurcations can arise for many different forms of $q(G)$ that satisfy the slope condition [Eq.~\eqref{eq: dlnF}] at the folds $\dd F=0$, so forecasting the folds from an ON-branch state requires knowing how $q(G)$ responds beyond that state. The basin-scale closure problem is then to approximate this response, which implicitly contains the changes in flow, tracer fields, and their coupling. Below we approximate the basin-scale transport response function $q(G)$ using additional cusp constraints, physical arguments, and numerical simulations to close the system.

\subsection{Transport response at the cusp}\label{sec:cusp}

As system parameters vary, the collapse and recovery folds can approach each other and merge at a cusp where both folds share the same state (e.g., Fig.~\ref{fig1}). At the cusp, this additional condition $\dd^2F=0$ provides another constraint on the transport response. With the fold condition, it fixes the slope and curvature of $q$ at the cusp in terms of $q_\star$, which allows a second-order approximation of $q(G)$ around the cusp (section~\ref{sec:approx}). Let a star ($\star$) denote the cusp state and introduce the logarithmic coordinate $\xi=\ln(G_\star/G)$, so that $\dd\xi=-\dd G/G$ measures fractional changes in the large-scale gradient. The cusp conditions $\dd F/\dd G=\dd^2F/\dd G^2=0$ are then equivalent to $(\ln F)_\xi=(\ln F)_{\xi\xi}=0$ at $\xi=0$, where subscripts denote derivatives. Using the first form of Eq.~\eqref{eq: dlnF} gives
\begin{align}\label{eq: logarithmic cusp conditions}
  0&=-1+f(q_\star)q_{\xi,\star},\\
  0&=f'(q_\star)q_{\xi,\star}^2
  +f(q_\star)q_{\xi\xi,\star},\nonumber
\end{align}
where $f'(q)=\dd f/\dd q$. The first condition is the fold condition of section~\ref{sec:fold}, $q_\xi=1/f(q)$ with $q_\xi=-\dd q/\dd\ln G$. The second makes the efficiency response $q_\xi$ and the fold requirement $1/f(q)$ change at the same rate along the branch, so that they touch without crossing. Combining these conditions gives the exact relation
\begin{equation}\label{eq: curvatur ratio}
\frac{q_{\xi\xi,\star}}{q_{\xi,\star}}
=
\frac{q_\star^2-1}{2q_\star^2}
=
\frac{f_{{\rm adv},\star}-f_{{\rm diss},\star}}
{2f_{{\rm adv},\star}}
=
\frac{J_{{\rm adv},\star}-J_{{\rm diss},\star}}
{2J_{{\rm adv},\star}}.
\end{equation}
Thus, the curvature of the transport efficiency is directly related to the imbalance between advective and dissipative transport at the cusp.

Solving for the transport efficiency at the cusp gives
\begin{equation}\label{eq: cusp curvature correction}
q_\star=\left(1-2\frac{q_{\xi\xi,\star}}{q_{\xi,\star}}\right)^{-1/2}.
\end{equation}
If the efficiency response changes slowly along the branch near the cusp, $|q_{\xi\xi,\star}/q_{\xi,\star}|\ll1$, then to leading order, the cusp occurs near equal dissipative and advective transport, 
\begin{equation}\label{eq: q*=1}
q_\star\simeq1 \quad \text{and} \quad J_{{\rm diss},\star}\simeq J_{{\rm adv},\star},
\end{equation}
where the joint flux leverage approaches its maximum $f(1)=1$. A cusp salinity efficiency of $q_\star\simeq 1$ is also supported by simulated folds where the collapse fold tends to be advection dominant $q_+>1$ and recovery tends to be dissipation dominant $q_-<1$, with both approaching $J_{\rm adv}\simeq J_{\rm diss}$ around the cusp (Fig.~\ref{fig2}a). The flux balance at this cusp point gives $G_\star\simeq F_\star/2$, where the cusp forcing $F_\star$ is approximated below. Below we use the leading order approximation $q_\star\simeq1$ to derive a second-order expansion of $q(G)$.

\begin{figure}[t!]
\centering
\includegraphics[width=\columnwidth]{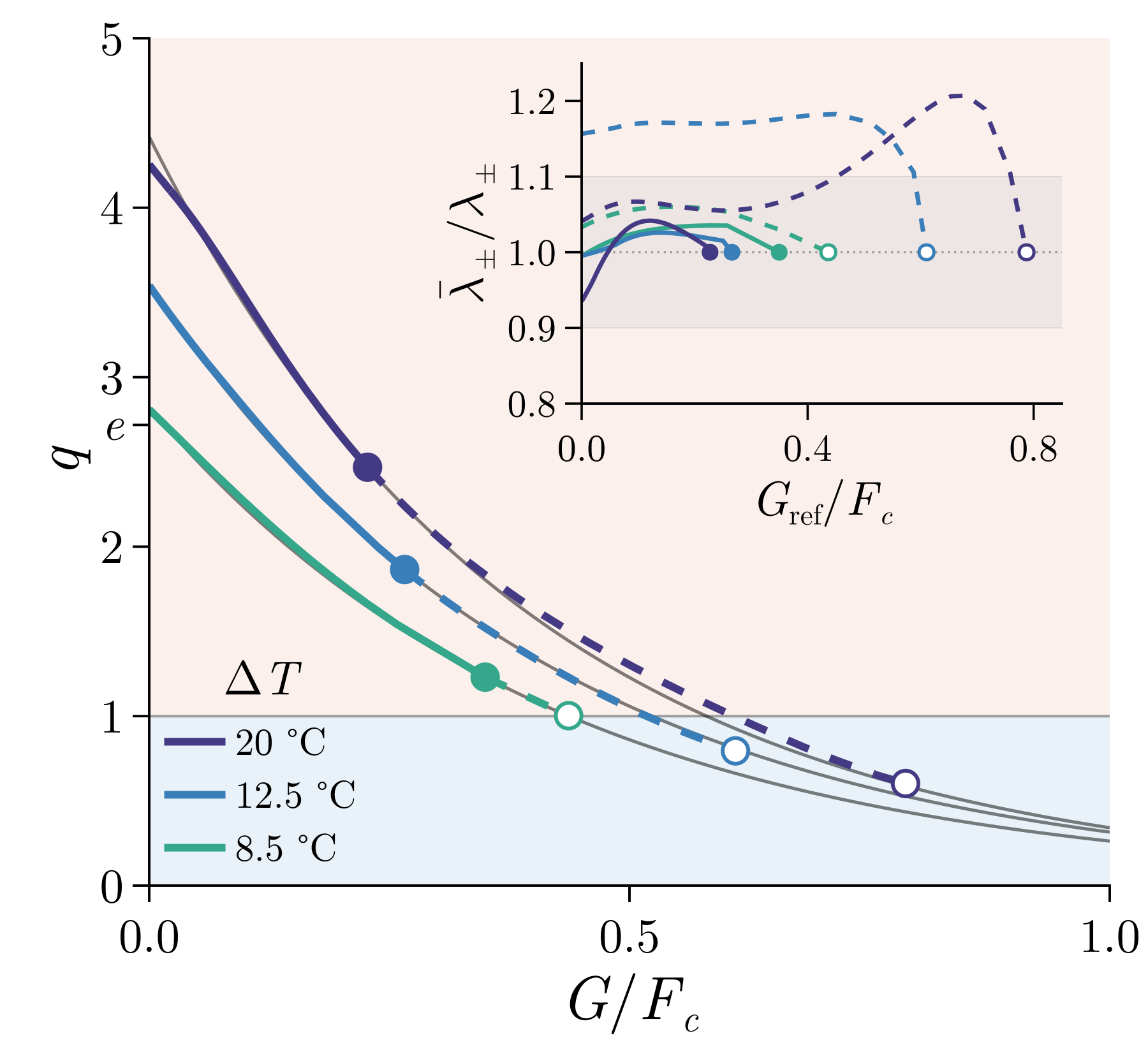}
\caption{Haline transport efficiencies $q$ versus the rescaled salinity gradients $G/F_c$ for the branches of Fig.~\ref{fig2}, from the ON branch through collapse to the recovery fold---the OFF branch, a distinct transport regime not analyzed, is omitted for clarity. Solid and dashed curves show stable and unstable equilibria, filled and open circles mark the collapse and recovery folds, and shading about $q=1$ is as in Fig.~\ref{fig2}. Gray curves are exponentials through each collapse fold, $q=q_+\exp(-\lambda_+(G-G_+))$, with decay rate $\lambda_+=(G_+f_{\rm adv}(q_+))^{-1}$ [Eq.~\eqref{eq: lambda fold constraint}]. Their agreement with the simulated branches shows the approximately exponential structure of $q(G)$ across the ON branch to the recovery fold. The tick at $q(G=0)=e$ marks the cusp value of the efficiency amplitude in the exponential closure [Eq.~\eqref{eq: q0 fold topology}]---the near-cusp $\Delta T=8.5\,^\circ$C branch reaches $q(G=0)$ slightly above $e$ as expected by the closure. Inset: ratio $\bar\lambda_\pm/\lambda_\pm$ of the average decay rate between a reference state $G_{\rm ref}$ and each fold [Eq.~\eqref{eq: avg lambda(G)}] to the decay rate at that fold, for collapse (solid) and recovery (dashed). The ratio is 1 at the fold by construction, and the shaded band marks $\pm10\%$. The collapse ratio stays close to 1 for reference states across the ON branch, whereas the recovery ratio departs further from 1.}
\label{fig3}
\end{figure}

\subsection{An approximation for $q(G)$}\label{sec:approx}

With $q_\star=1$, the cusp conditions [Eq.~\eqref{eq: logarithmic cusp conditions}] give $q_{\xi,\star}=1$ and $q_{\xi\xi,\star}=0$, so that near the cusp $q=1+\xi+O(\xi^3)=1+\ln(G_\star/G)+O(\xi^3)$. The exponential $q=\exp(1-G/G_\star)$ shares the same value, slope, and curvature at $G=G_\star$, so the logarithmic and exponential forms agree through second order near the cusp. Away from the cusp they differ. As the salinity gradient approaches zero $G\to 0$, the exponential form approaches the finite value $q\to e$, whereas the logarithmic form diverges. A finite limiting efficiency is consistent with a finite temperature-driven circulation maintained by thermal forcing as freshwater forcing tends to zero, and the simulated branches indeed reach finite $q$ at small $G$ and $F$ (Fig.~\ref{fig2}a, Fig.~\ref{fig3}). These properties motivate an exponential approximation for $q(G)$, whose accuracy away from the cusp we test.

To describe the branch about an arbitrary reference state and quantify departures from the cusp approximation, we introduce the local transport efficiency decay rate,
\begin{equation}\label{eq: lambda(G)}
  \lambda(G)=-\frac{\dd\ln q}{\dd G},
\end{equation}
which measures the fractional decrease in \(q\) per unit increase in the tracer gradient \(G\). The decay rate has units of forcing $F^{-1}$, thus $\lambda^{-1}$ sets the local forcing scale. Expanding \(\ln q\) about a reference state \((G_{\rm ref},q_{\rm ref})\) gives the local exponential $q(G)\simeq q_{\rm ref}\exp(-\lambda_{\rm ref}(G-G_{\rm ref}))$, whose leading correction, $-\tfrac12(\dd\lambda/\dd G)_{\rm ref}(G-G_{\rm ref})^2$ in the exponent, depends on how $\lambda$ changes along the branch. 

At a fold, the $\ln q$ form of the fold condition [Eq.~\eqref{eq: dlnF}] gives the decay rate in terms of the fold efficiency,
\begin{equation}\label{eq: lambda fold constraint}
\lambda_\pm G_\pm =f_{\rm adv}(q_\pm)^{-1}.
\end{equation}
The cusp constraint [Eq.~\eqref{eq: cusp curvature correction}] also gives the exact relation
\begin{equation}\label{eq: cusp decay rate curvature}
  q_\star = \left(1+\left.\frac{\dd\ln\lambda}{\dd\ln G}\right|_\star\right)^{-1/2}.
\end{equation}
The small-curvature approximation $q_\star\simeq1$ [Eq.~\eqref{eq: q*=1}] is therefore equivalent to a decay rate that varies weakly at the cusp, $|\dd\ln\lambda/\dd\ln G|_\star\ll1$, where a constant decay rate places the cusp exactly at $q_\star=1$. The exponential approximation is thus consistent with the cusp approximation of section~\ref{sec:cusp}. At a cusp with $q_\star=1$, Eq.~\eqref{eq: lambda fold constraint} gives $\lambda_\star=1/G_\star$, and the flux balance gives the cusp forcing $F_\star=2G_\star=2/\lambda_\star$.

Over a finite interval along a bifurcation branch, the decay rate can vary. Integrating Eq.~\eqref{eq: lambda(G)} from the reference state gives the average decay rate
\begin{equation}\label{eq: avg lambda(G)}
  \bar\lambda(G)= \frac{1}{G-G_{\rm ref}}
  \int_{G_{\rm ref}}^{G}\!\lambda(G)\,\dd G
\end{equation}
which defines the exact exponential representation for the transport efficiency:
\begin{equation}\label{eq: q(G) general}
  q(G)=q_{\rm ref}\,\exp\!\Big(
  -\bar\lambda(G)(G-G_{\rm ref})\Big).
\end{equation}
Branch closure requires an approximation for the unknown average decay rate $\bar\lambda(G)$. Replacing it by $\lambda_{\rm ref}$ gives the local exponential approximation.

Figure~\ref{fig3} compares the simulated $q(G)$ curves at different $\Delta T$ (contours of Fig.~\ref{fig1}), near and far from the cusp, with exponential approximations based on the decay rate at the collapse fold, $q=q_+\exp(-\lambda_+(G-G_+))$ with $\lambda_+$ from Eq.~\eqref{eq: lambda fold constraint}. We generally find approximately exponential structure in $q(G)$ up to the recovery fold across a range of simulated parameters, with larger departures from exponential behavior farther from the cusp. These results motivate using an exponential approximation $q\propto\exp(-\lambda G)$ [Eq.~\eqref{eq: q(G) general}] to close the flux balance. This closure retains parameters representing a pre-collapse reference state $(G_{\rm ref},q_{\rm ref})$, which in general differ between branches, and a representation for the decay scale $\lambda$. Thus forecasting folds from the reference state requires estimating $\lambda$ (section~\ref{sec:forecasts}).

\section{Tipping point forecasts}\label{sec:forecasts}

We now use the exponential approximation for $q(G)$ to close the flux balance $F(G)$ and forecast the folds from an ON-branch reference state $(G_{\rm ref},q_{\rm ref})$---that is, to predict whether folds exist and at what forcing, using only information available before collapse. We first derive exact relations between the reference state and each fold and show that the exponential closure reproduces the cusp-catastrophe geometry. These relations do not determine the folds from the reference state alone, and we close them in two ways: local forecasts extending the reference-state decay rate $\lambda_{\rm ref}$ to both folds (section~\ref{sec:local}), and global forecasts anchoring the cusp at the conductive forcing scale $F_c$ [Eq.~\eqref{eq: Fc definition}], which requires no response information beyond the reference state (section~\ref{sec:global}). Section~\ref{sec:prediction_tests} tests both methods against the parameter ensemble (Table~\ref{tab: parameter ensemble}).

Relating an ON-branch reference state to a fold requires following the transport response $q(G)$ between them. At each fold, the decay rate satisfies Eq.~\eqref{eq: lambda fold constraint}, $\lambda_\pm G_\pm=f_{\rm adv}(q_\pm)^{-1}$. Between the reference state and the fold, the integrated representation Eq.~\eqref{eq: q(G) general} evaluated at $G_\pm$ gives
\begin{equation}\label{eq: reference to fold propagation}
\ln\frac{q_{\rm ref}}{q_\pm}=\bar\lambda_\pm(G_\pm-G_{\rm ref}),
\end{equation}
where $\bar\lambda_\pm=\bar\lambda(G_\pm)$ is the average decay rate from the reference state to that fold. Combining these relations gives the general reference-to-fold constraint
\begin{equation}\label{eq: general reference fold constraint}
\ln\frac{q_{\rm ref}}{q_\pm}=\frac{\bar\lambda_\pm/\lambda_\pm}{f_{\rm adv}(q_{\pm})}\left(1-\frac{G_{\rm ref}}{G_\pm}\right).
\end{equation}
The corresponding forcing threshold follows from the flux balance,
\begin{equation}\label{eq: flux balance at folds}
  F_{\pm}=G_\pm(1+q_\pm^2)=\frac{2}{\lambda_\pm f^2(q_\pm)}.
\end{equation}
These relations are exact, but the reference state $(G_{\rm ref},q_{\rm ref})$ alone does not determine the fold locations. A prediction requires additional constraints on the transport response to determine $q_\pm$ and either $G_\pm$ or $\lambda_\pm$.

As a first approximation towards closing this system, we take $\bar\lambda_\pm/\lambda_\pm\simeq1$, replacing the reference-to-fold average decay rate by the decay rate at that fold. Equivalently, the exponential through each fold with that fold's decay rate passes through the reference state, as for the gray curves in Fig.~\ref{fig3}. The inset of Fig.~\ref{fig3} shows that $\bar\lambda_+/\lambda_+$ stays within 10\% of unity (shaded) for all reference states shown, whereas $\bar\lambda_-/\lambda_-$ leaves this range on the branches farther from the cusp, so the approximation is more accurate for the collapse fold than for the recovery fold. A constant decay rate satisfies this condition exactly---applying it separately to each fold also permits variation along the branch and $\lambda_+\ne\lambda_-$. With this approximation, Eq.~\eqref{eq: general reference fold constraint} can be written as
\begin{equation}\label{eq: qref to q+-}
  q_{\rm ref}\exp(\lambda_\pm G_{\rm ref})
  \simeq q_\pm\exp\!\big(f_{\rm adv}(q_\pm)^{-1}\big).
\end{equation}
The left side extrapolates the reference efficiency to $G=0$ with the fold decay rate, and the right side depends only on the fold efficiency $q_\pm$.

To examine the resulting fold geometry before specifying how the decay rate is estimated, consider exponential $q(G)$ with a common decay rate $\lambda>0$:
\begin{equation}\label{eq: q0 def}
  q(G)\simeq q_0\exp(-\lambda G),
  \qquad
  q_0=q_{\rm ref}\exp(\lambda G_{\rm ref}).
\end{equation}
Here $q_0$ is the efficiency amplitude extrapolated from the reference state to $G=0$ ($F=0$), where it estimates how efficiently the thermally driven circulation transports salinity in the absence of freshwater forcing. Substituting this exponential approximation into the flux balance gives
\begin{equation}\label{eq: exponential flux balance}
  F(G;q_0) \simeq G\left(1+q_0^2e^{-2\lambda G}\right)
\end{equation}
or by eliminating $G$
\begin{equation}\label{eq: ln flux balance}
  \lambda F(q;q_0)\simeq(1+q^2)\ln\!\left(\frac{q_0}{q}\right).
\end{equation}
This expresses the equilibrium response in terms of $q_0$ and the rescaled forcing $\lambda F$. Combining this closure with the fold condition [Eq.~\eqref{eq: lambda fold constraint}], or equivalently taking a common decay rate in Eq.~\eqref{eq: qref to q+-}, gives the fold efficiencies $q_\pm$ as a function of $q_0$:
\begin{equation}\label{eq: q(q0)}
  q_0=q_\pm\exp\!\big(f_{\rm adv}(q_\pm)^{-1}\big).
\end{equation}
The right-hand side of this nonlinear expression has a minimum of $e$ at the cusp $q_\pm=1$, below which no folds exist. Folds therefore require a sufficiently efficient thermally driven circulation: for $q_0<e$, the initiated ON circulation is too weak to suppress salinity gradients as the freshwater forcing increases, and thus no tipping points exist (e.g., $\Delta T=8.5^\circ$C near-cusp branch with $q_0\simeq 2.8\gtrsim e$ in Fig.~\ref{fig3}). Thus $q_0$ determines whether folds exist within this approximation, while $\lambda^{-1}$ sets their forcing scale:
\begin{equation}\label{eq: q0 fold topology}
  q_0
\begin{cases}
<e: & \text{no folds},\\
=e: & \text{cusp } q_\pm=q_\star=1,\\
>e: & \text{two folds } 0<q_-<1<q_+.
\end{cases}
\end{equation}
Together with $\lambda F_\pm=2/f^2(q_\pm)$, these relations define the fold boundaries in the $(q_0,\lambda F)$ plane, meeting at the approximated cusp $(e,2)$. 

Within the exponential closure [Eq.~\eqref{eq: q0 def}], the width of the bistable region in the $(q_0,\lambda F)$ plane increases with $q_0$. Since $\partial(\lambda F)/\partial q|_{q_0}=0$ at each fold, differentiating Eq.~\eqref{eq: ln flux balance} along the fold boundaries gives
\begin{equation}\label{eq: bistability width derivative}
\frac{\dd \big[\lambda(F_+-F_-)\big]}{\dd\ln q_0} =q_+^2-q_-^2>0,
\end{equation}
showing that the predicted bistability width $\lambda(F_+-F_-)$ increases for all $q_0$ past the cusp $q_0=e$. Expanding the fold relation about $q_\star=1$ gives the near-cusp scaling as \(q_0\downarrow e\),
\begin{equation}\label{eq: bistability width cusp}
\lambda(F_+-F_-) \sim \frac{8}{3}\left[\ln\!\left(\frac{q_0}{e}\right)\right]^{3/2}.
\end{equation}
This recovers the characteristic $3/2$ scaling of the bistable interval as two saddle-node boundaries approach a smooth cusp catastrophe \citep{Arnold1984,Kuznetsov1998,Klose2020}. The same scaling arises in the asymptotic analysis of two-dimensional thermohaline convection \citep{CessiYoung1992} and follows from using a smooth quadratic advective-exchange law in the \citet{Stommel1961} box model \citep{Cessi1994}. By contrast, the original \citet{Stommel1961} model gives a power of $2$ scaling of the bistable interval because its absolute-value exchange law is nondifferentiable at zero circulation \citep{ThualMcWilliams1992}.

Within the exponential closure, the existence and location of the folds therefore follow from two quantities, the amplitude $q_0$ and the decay rate $\lambda$, which must be estimated from information available before collapse. These forecasts rely on $\bar\lambda_\pm/\lambda_\pm\simeq1$ holding between the reference state and each fold. For a smooth transport response, this ratio approaches unity as the reference state approaches the fold, while its accuracy over larger intervals must be tested (section~\ref{sec:prediction_tests}). Predicting the full fold states $(F_\pm,G_\pm,q_\pm)$ also requires one more constraint, on either $\lambda_\pm$ or $G_\pm$, which the local and global forecasts below provide.

\subsection{Local forecast}\label{sec:local}

The first closure extends the reference-state decay rate toward both folds by assuming 
\begin{equation}\label{eq: lambda=lambda_ref}
  \lambda(G)\simeq \lambda_{\rm ref}.
\end{equation} 
This gives the leading local approximation to $\ln q(G)$ introduced above. Taking $\lambda=\lambda_{\rm ref}>0$ in Eq.~\eqref{eq: q0 def} gives $q_0=q_{\rm ref}\exp(\lambda_{\rm ref}G_{\rm ref})$, which determines whether the approximation predicts folds through Eq.~\eqref{eq: q0 fold topology}. For $q_0>e$, Eq.~\eqref{eq: q(q0)} determines the collapse and recovery efficiencies $q_\pm$. Their forcing thresholds then follow from Eq.~\eqref{eq: flux balance at folds} or Eq.~\eqref{eq: ln flux balance} as
\begin{equation}\label{eq: local fold F}
  \lambda_{\rm ref}F_\pm=\frac{2}{f^2(q_\pm)}=(1+q_\pm^2)
  \ln\!\left(\frac{q_0}{q_\pm}\right).
\end{equation}

This closure requires measurements of the reference state $(G_{\rm ref},q_{\rm ref})$ and its local decay rate $\lambda_{\rm ref}$. Estimating the decay rate requires the transport response of nearby equilibria to a small change in forcing. For a smooth transport response and an accurately determined decay rate, the local forecast of the collapse fold converges to $F_+$ as the reference state approaches it. The shrinking reference-to-fold interval reduces the influence of decay rate $\lambda(G)$ changes along the branch. Forecasts from reference states further from collapse depend on how well $\lambda_{\rm ref}$ represents the response over larger intervals. In particular, the local forecast of the recovery fold requires $\lambda_{\rm ref}$ to represent the branch from the reference state through collapse to recovery, so $F_-$ predictions from local forecasts may remain inaccurate even when collapse is well predicted, consistent with the larger departures of $\bar\lambda_-/\lambda_-$ in Fig.~\ref{fig3}.

\subsection{Globally-constrained forecast}\label{sec:global}

An alternative closure uses the conductive forcing scale $F_c$ [Eq.~\eqref{eq: Fc definition}] to constrain the fold locations. Near $F_c$, the conductive temperature and salinity fields nearly compensate and can sustain only a weak circulation, which motivates the estimate $F_-\sim F_c$ for the recovery fold (section~\ref{sec: framework}). The flux balance supports this estimate only as a limit: as $q_-\to0$, $F_-/G_-\to1$ exactly, and $F_-\to F_c$ if the weak recovery state also approaches conductive compensation. Rather than extend this limit to finite $q_-$, we use $F_c$ to approximate the forcing at the cusp, where the recovery and collapse folds meet. This allows fold predictions from $F_c$ plus an ON-branch reference state $(q_{\rm ref},G_{\rm ref})$, without estimating the local decay rate $\lambda_{\rm ref}$. 

\begin{figure*}[t!]
\centering
\includegraphics[width=\textwidth]{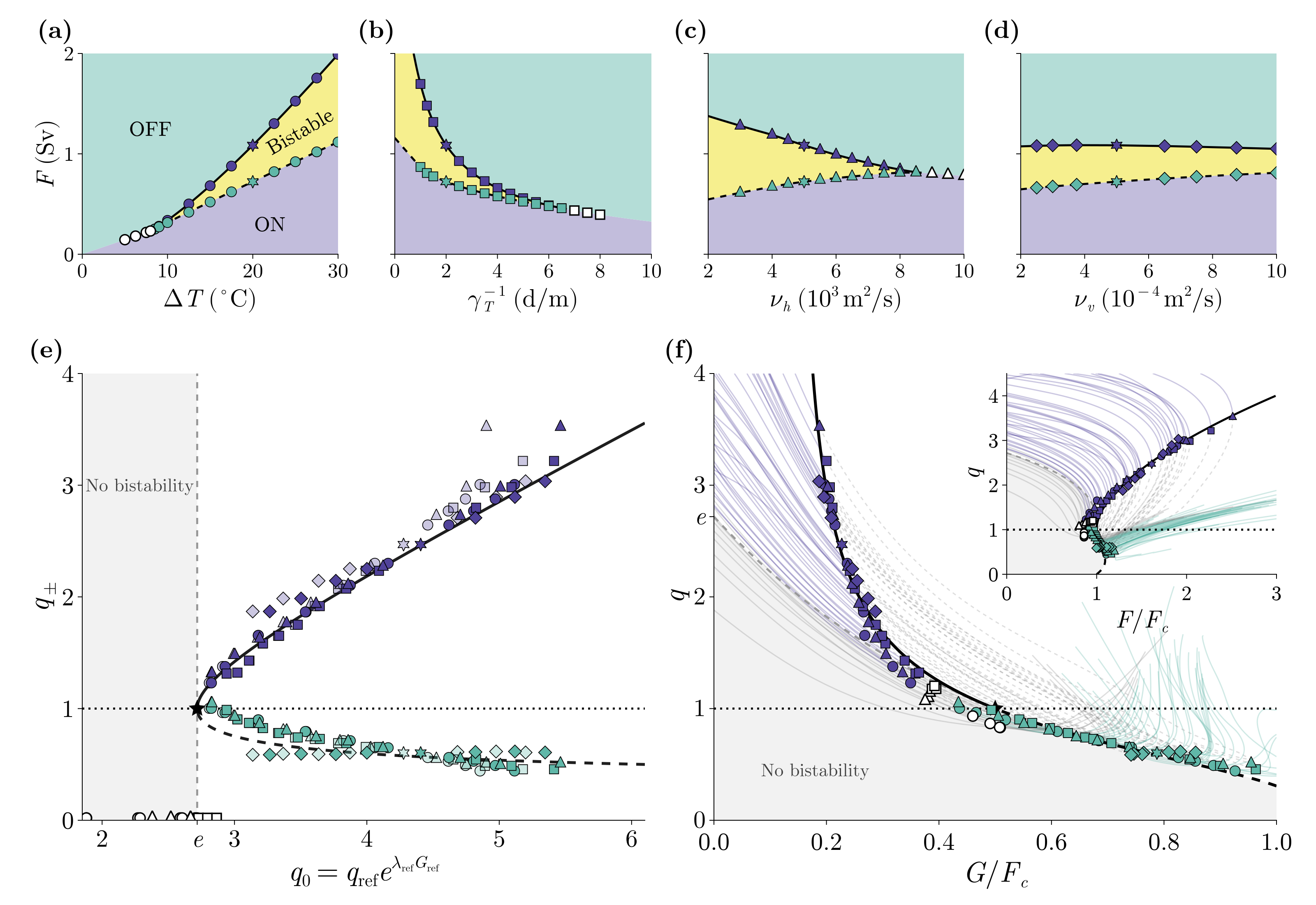}
\caption{Parameter dependence of freshwater-forcing bifurcation simulations and organizing basin-scale closure approximations. (a--d) Fold boundaries projected onto freshwater-forcing--parameter planes (as in Fig.~\ref{fig1}). Markers show individual simulations at fixed wind stress: collapse forcing \(F_+\) (purple) and recovery forcing \(F_-\) (green) under variations of thermal contrast \(\Delta T\) (circles), thermal surface restoring time scale (per unit depth) \(\gamma_T^{-1}\) (squares), horizontal viscosity/diffusivity \(\nu_h\) (triangles), and vertical viscosity/diffusivity \(\nu_v\) (diamonds). White markers denote simulations with no bistability. Purple, green, and yellow shading denote the ON, OFF, and bistable regions, respectively. Black solid and dashed curves trace the collapse and recovery boundaries. Hexagram stars mark the default simulation (Table~\ref{tab: parameter ensemble}). (e) Haline fold efficiencies \(q_\pm\) versus the local exponential efficiency amplitude \(q_0=q_{\rm ref}\exp(\lambda_{\rm ref}G_{\rm ref})\). References are selected on the ON branch at relative distances to the first fold of \((F_+-F_{\rm ref})/F_c=1\) (light) and \(0.5\) (dark). Black curves show the predicted collapse (solid) and recovery (dashed) efficiencies, meeting at the cusp \((q_\star,q_0)=(1,e)\) marked by $\star$ [Eq.~\eqref{eq: q(q0)}]. The gray region \(q_0<e\) predicts no bistability under the exponential closure [Eq.~\eqref{eq: q0 fold topology}]. White markers along the bottom indicate the absence of folds for the monostable simulations in panels (a--d). (f) Haline transport efficiency curves \(q(G)\) and marked folds compared with the globally-constrained approximation $G_\pm(q_\pm)/F_c$ [black solid and dashed curves; Eq.~\eqref{eq: G(q) locus}]. Faint purple and green branches show simulated ON and OFF equilibria, with dashed gray segments between folds; branches without folds are gray. The star marks the assumed cusp $(G_\star/F_c,q_\star)=(1/2,1)$. The inset shows the same branches against freshwater forcing \(F/F_c\), with globally-constrained fold locus approximation in black [Eq.~\eqref{eq: F locus}]. The boundary of the gray regions in (f) and inset follows the approximated critical exponential with $q_0=e$ and $\lambda=1/G_\star=2/F_c$ for \(q=e\exp(-G/G_\star)=\exp(1-2G/F_c)\). Dotted horizontal lines in (e,f) mark \(q=1\). Fluxes are normalized by the conductive forcing scale \(F_c\) [Eq.~\eqref{eq: Fc definition}].}
\label{fig4}
\end{figure*}

\begin{figure*}[t!]
\centering
\includegraphics[width=\textwidth]{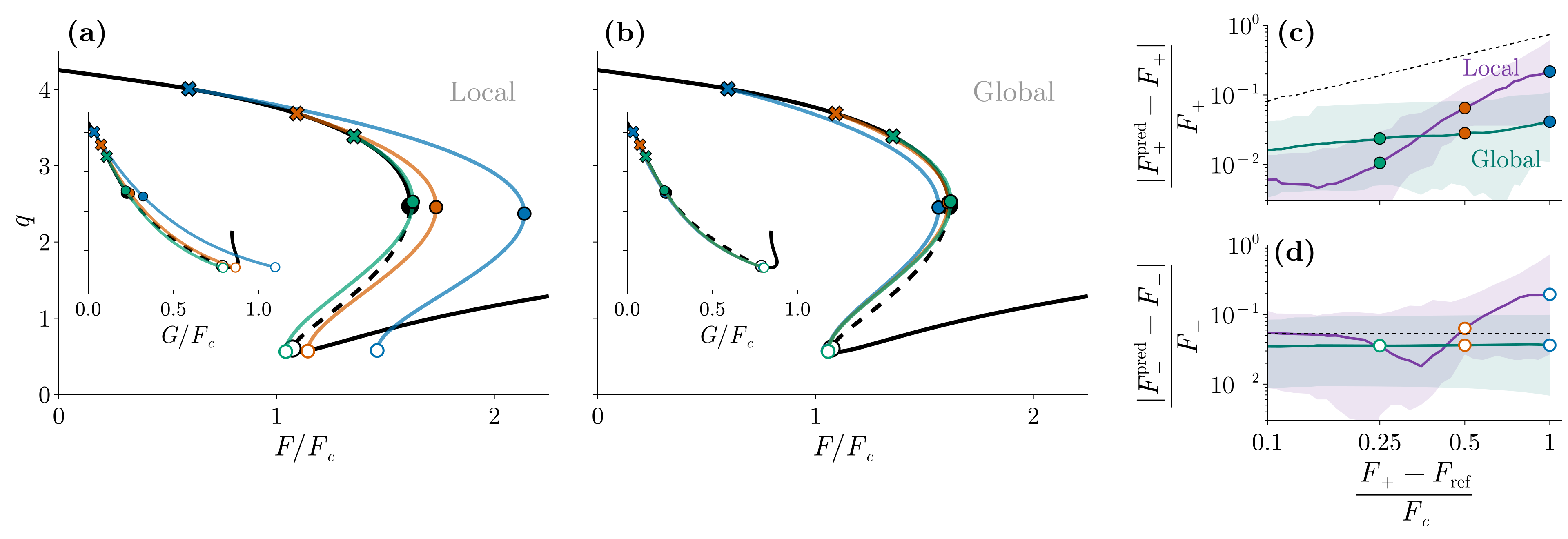}
\caption{Local and global forecasts of freshwater-forcing bifurcations. (a,b) Haline transport efficiency \(q\) versus freshwater forcing \(F/F_c\) for the default simulation (black curves with dashed saddle; Table~\ref{tab: parameter ensemble}), compared with predictions from the local forecast (a) and globally-constrained forecast (b). Colored crosses mark ON reference states at relative distances from the first fold \((F_+-F_{\rm ref})/F_c=1\) (blue), \(0.5\) (orange), and \(0.25\) (green). Corresponding colored curves show the predicted branches through collapse and recovery. Filled and open circles mark collapse and recovery folds, respectively. The insets in (a,b) show the same branches against the realized gradient \(G/F_c\). Local predictions use \(\lambda=\lambda_{\rm ref}\). Global branches are drawn using a cubic interpolation of the mean decay rate \(\bar\lambda(G)\) between predicted $\lambda_+$ and $\lambda_-$ that preserves \(\bar\lambda_\pm/\lambda_\pm=1\) at both predicted folds. The interpolation supplies the displayed branch shape without changing either fold prediction. Across the parameter simulations, the global predicted $\lambda_+$ exceeds $\lambda_-$ by \(\lesssim 2\%\) on average. (c,d) Prediction errors \(\lvert F_\pm^{\rm pred}-F_\pm\rvert/F_\pm\) for collapse $F_+$ (c) and recovery $F_-$ (d) versus ON-branch reference distance to the collapse fold across all bistable parameter simulations in Fig.~\ref{fig4}. Purple and teal curves show median errors for the local and global methods, respectively, with shading spanning 10th--90th percentiles. Colored circles highlight the three reference distances and prediction errors shown in (a,b). The black dashed line in (c) shows the median relative forcing distance to collapse, $(F_+-F_{\rm ref})/F_+$, corresponding to the trivial baseline prediction $F_+^{\rm pred}=F_{\rm ref}$. Both methods have median collapse errors below this baseline. The local collapse prediction improves as the reference approaches the first fold, while the global prediction is less sensitive to reference distance. The black dashed line in (d) shows the median error of the baseline recovery prediction $F_-^{\rm pred}=F_c$, $\lvert F_c-F_-\rvert/F_-$, which does not depend on the reference state. The global method has median recovery errors just below this baseline at all reference distances, whereas the local method exceeds it for the most distant references. Fluxes are normalized by the conductive forcing scale \(F_c\) [Eq.~\eqref{eq: Fc definition}].}
\label{fig5}
\end{figure*}

\begin{figure}[t!]
\centering
\includegraphics[width=\columnwidth]{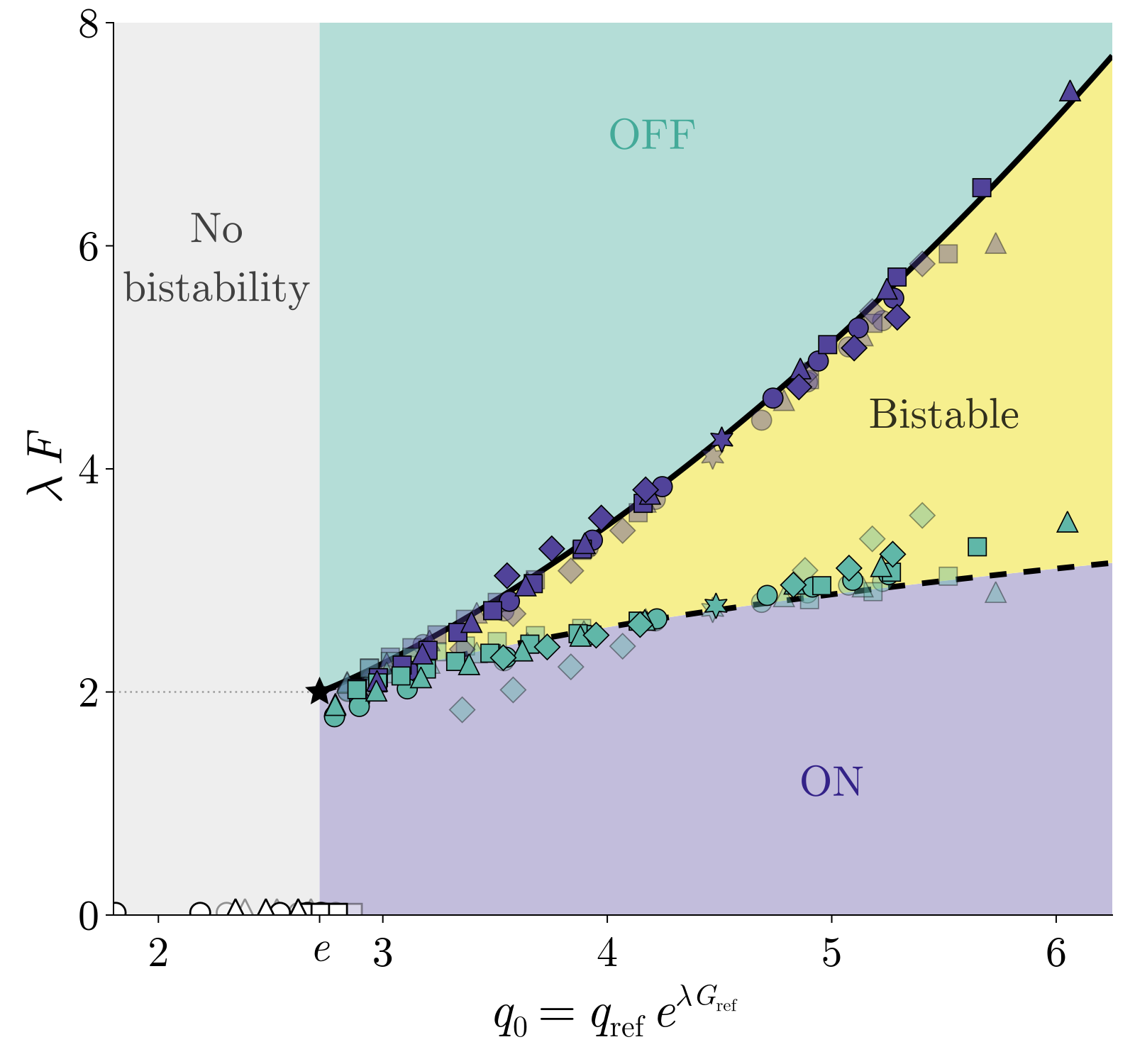}
\caption{Predicted phase diagram. Rescaled freshwater-forcing \(\lambda F\) versus efficiency amplitude \(q_0=q_{\rm ref}\exp(\lambda G_{\rm ref})\). Markers indicate collapse (purple) and recovery (green) folds for the individual simulations as in Fig.~\ref{fig4}. Each simulated fold is placed in the $(q_0=q_{\rm ref}e^{\lambda G_{\rm ref}},\ \lambda F)$ plane using a local or global estimation of $\lambda$ at each fold. Faint markers use the local approximation $\lambda=\lambda_{\rm ref}$. Dark markers use global predictions of the collapse \(\lambda=\lambda_+\) and recovery \(\lambda=\lambda_-\) decay rates for the respective folds. Both methods use the same ON reference states at nominal distance \((F_+-F_{\rm ref})/F_c=1/3\), where their median collapse-prediction errors are similar (Fig.~\ref{fig5}c). Black curves show the predicted collapse (solid) and recovery (dashed) fold-boundary predictions from Eq.~\eqref{eq: ln flux balance}. Both use the constant-decay rate closure \(q=q_0\exp(-\lambda G)\) and meet at the cusp ($\star$) \((q_0,\lambda F)=(e,2)\). These boundaries apply to both local and global $\lambda$ estimates. Purple, green, and yellow shading denote the ON, OFF, and bistable regions of this closure, respectively. The gray region \(q_0<e\) predicts no bistability. White markers identify monostable simulations (see Fig.~\ref{fig4}a--d).}
\label{fig6}
\end{figure}

At the cusp, the two folds merge, $F_\pm=F_\star$. As a first approximation, we assume that the recovery scaling extends to the cusp, giving $F_\star\simeq F_c$. Combining this with $q_\star\simeq1$ [Eq.~\eqref{eq: q*=1}], the flux balance gives $G_\star\simeq F_c/2$. To carry this anchor to both folds, we measure the gradient relative to $F_c$ through $\varepsilon=\ln(F_c/G)$. At each fold, the branch has tangent slope $q_{\varepsilon,\pm}=1/f(q_\pm)$ [first form of Eq.~\eqref{eq: dlnF}]. At the approximate cusp, this slope is unity ($f(q_\star=1)=1$) and $\varepsilon_\star=\ln(F_c/G_\star)\simeq\ln2$. The local expansion to the folds is $q_\pm= q_{I_\star} + f(q_\pm)^{-1}\varepsilon_\pm+O(\varepsilon_{\pm})^2$, where both folds meet at the cusp $q_\pm=q_\star=1$ giving the cusp-intercept $q_{I_\star}=1-\ln2$. We close the fold geometry by assuming that both folds still pass through this intercept even away from the cusp, $q_\pm\simeq q_{I_\star} + f(q_\pm)^{-1}\ln(F_c/G_\pm)$. Rearranging gives the global closure of the fold gradients
\begin{equation}\label{eq: G(q) locus}
  \frac{G_\pm}{F_c}\simeq \exp\Big(-f(q_{\pm})(q_\pm-q_{I_\star})\Big).
\end{equation}

Combining this global closure with the reference-to-fold constraint [Eq.~\eqref{eq: general reference fold constraint}], and taking $\bar\lambda_\pm/\lambda_\pm\simeq1$, gives
\begin{equation}\label{eq: q(qref) locus}
  \ln\frac{q_{\rm ref}}{q_\pm}\simeq f_{\rm adv}(q_{\pm})^{-1}\left(1-\frac{G_{\rm ref}}{G_\pm(q_\pm)}\right).
\end{equation}
Given an ON-branch reference state $(q_{\rm ref},G_{\rm ref})$ and $F_c$, this implicit equation determines the candidate fold efficiencies $q_\pm$. The collapse and recovery predictions use the solutions $q_+>1$ and $0<q_-<1$ with $G_\pm>G_{\rm ref}$ from Eq.~\eqref{eq: G(q) locus}. The forcing thresholds follow from the flux balance:
\begin{equation}\label{eq: F locus}
  F_\pm=G_\pm(q_\pm)(1+q_\pm^2).
\end{equation}
For $G_{\rm ref}=0$, the efficiency relation Eq.~\eqref{eq: q(qref) locus} reduces to
Eq.~\eqref{eq: q(q0)} with $q_0=q_{\rm ref}$. The fold decay rates are recovered by $\lambda_\pm = (G_\pm(q_\pm)f_{\rm adv}(q_\pm))^{-1}$ [Eq.~\eqref{eq: lambda fold constraint}] and are in general not equal $\lambda_+\neq \lambda_-$. At the assumed cusp, $q_\star=1$ and $G_\star=F_c/2$, Eq.~\eqref{eq: q(qref) locus} reduces to
\begin{equation}\label{eq: global critical reference}
  q_{\rm ref}\exp\!\left(2G_{\rm ref}/F_c\right)=e.
\end{equation}
This is the $q_0=e$ cusp condition [Eq.~\eqref{eq: q0 fold topology}] evaluated with the cusp decay rate $\lambda_\star=2/F_c$. Reference states with $q_{\rm ref}\exp(2G_{\rm ref}/F_c)>e$ are therefore predicted to lie on branches with two folds, and those with smaller values on branches without folds, so the global closure forecasts whether tipping points exist from the reference state and $F_c$ alone.

A global forecast therefore requires one ON-branch equilibrium $(q_{\rm ref},G_{\rm ref})$ and the conductive forcing scale $F_c$, which follows from the linear conductive problem (section~\ref{sec: framework}), without estimating a local response derivative. Its accuracy depends on the cusp anchor ($F_\star\simeq F_c$ and $q_\star\simeq1$), on the shared tangent intercept $q_{I_\star}=1-\ln2$, and on $\bar\lambda_\pm/\lambda_\pm\simeq1$. Unlike local-forecast errors, errors from the cusp anchor and intercept do not vanish as the reference state approaches the collapse fold, because the fold gradients follow from the closure locus [Eq.~\eqref{eq: G(q) locus}] rather than from the branch itself.

\section{Numerical tests of tipping-point forecasts}\label{sec:prediction_tests}

We test the local and globally-constrained forecasting methods against freshwater-forcing bifurcation simulations for a range of imposed temperature contrasts $\Delta T$, thermal restoring timescales $\gamma_T^{-1}$, and horizontal and vertical viscosities/diffusivities $\nu_h$ and $\nu_v$, with wind stress held fixed (section~\ref{sec: framework}; Table~\ref{tab: parameter ensemble}). These parameter changes alter the circulation and tracer fields and their responses to forcing, shifting the collapse and recovery tipping points and changing the width and existence of the bistable regime (Fig.~\ref{fig4}a--d). In the forecasts, these effects enter only through the reference state $(G_{\rm ref},q_{\rm ref})$ and the forcing scale, $\lambda_{\rm ref}^{-1}$ for local forecasts or $F_c$ for global forecasts. We take reference states along each ON branch at different distances from collapse. The forecasts use no information from the simulated folds, and the closures contain no parameters fitted to them---the simulated folds are used only to evaluate the forecasts. These tests assess how well the basin-scale framework captures the bifurcation structure and how accurately its closures predict the tipping points.

Figure~\ref{fig4}e compares the simulated transport efficiencies at the folds $q_\pm$ with the fold-efficiency predictions [Eq.~\eqref{eq: q(q0)}], using $q_0=q_{\rm ref}e^{\lambda_{\rm ref}G_{\rm ref}}$ evaluated from an ON-branch reference state and its local decay rate $\lambda_{\rm ref}$. The predicted collapse and recovery efficiencies generally match the simulations across the parameter ensemble, and the monostable simulations cluster at $q_0\lesssim e$, consistent with the predicted absence of folds below the cusp [Eq.~\eqref{eq: q0 fold topology}]. Predictions of the collapse efficiency improve for references closer to the fold, while recovery and near-cusp states show larger departures. Near the cusp, the recovery efficiencies lie slightly above the prediction $q_\star=1$, which may be attributed to an imperfect closure approximation and/or residual wind driven circulation effects.

Figure~\ref{fig4}f tests the global closure by comparing simulated fold gradients $G_\pm$ and efficiencies $q_\pm$ with the global locus $G_\pm(q_\pm)$ [Eq.~\eqref{eq: G(q) locus}]. While the range branches $q(G/F_c)$ is broad across model parameters (variable $q_0$), the fold locations $q_\pm(G_\pm/F_c)$ are well organized onto the global locus. The inset shows the corresponding organization in $q(F)$: recovery folds remain near the conductive forcing scale $F_-/F_c$, whereas collapse points span a much larger range of $F/F_c$, in broad agreement with the global closure predictions.

Figure~\ref{fig5}a,b compares local and global forecasts from three ON-branch reference states with the simulated default bifurcation diagram (Table~\ref{tab: parameter ensemble}), and Fig.~\ref{fig5}c,d summarizes the forecast errors across the parameter ensemble. The median local collapse error decreases from about 20\% to below 1\% as the reference distance from the collapse fold $(F_+-F_{\rm ref})/F_c$ decreases from 1 to 0.1, whereas the global collapse error varies more weakly, from about 4\% to 2\% (Fig.~\ref{fig5}c). The two methods are therefore complementary: the global forecast is more accurate for distant references, and the local forecast close to collapse. Both improve substantially on the trivial baseline $F_+^{\rm pred}=F_{\rm ref}$, whose error is the remaining distance to collapse. For recovery, the conductive forcing scale alone provides a stronger baseline, $F_-^{\rm pred}=F_c$, with median errors of a few percent (Fig.~\ref{fig5}d). The global recovery forecast improves modestly on this baseline at all reference distances, whereas the local forecast exceeds it for the most distant references. The local recovery forecast depends on how well $\lambda_{\rm ref}$ represents $q(G)$ between the reference state and the recovery fold, an interval that remains finite as the reference approaches collapse. For the global method, $F_c$ constrains recovery through the assumed cusp and fold geometry [Eq.~\eqref{eq: G(q) locus}], giving forecasts that depend much less on the reference location.

The approximate transport response closure $q(G)\simeq q_0e^{-\lambda G}$ organizes the parameter-dependent bifurcation structure onto a common bifurcation manifold on the $(q_0,\lambda F)$-plane (Fig.~\ref{fig6}). The $F_\pm$ fold boundaries follow from the flux balance with the exponential approximation for $q(G)$ with constant decay rate $\lambda$ [Eq.~\eqref{eq: ln flux balance}], meeting at the cusp $(q_0,\lambda F)=(e,2)$. Within this approximation, increasing \(q_0\) beyond \(e\) widens the bistable interval [Eq.~\eqref{eq: bistability width derivative}], while $\lambda^{-1}$ sets the dimensional forcing scale. Using decay rate estimates from either prediction method, the measured collapse folds closely follow the predicted collapse boundary, while recovery folds show larger departures from the recovery boundary. Thus $q_0$ and the forcing scale $\lambda^{-1}$ approximately capture how variations in temperature contrast, restoring, and mixing shift the simulated fold locations, even as the underlying circulation and tracer fields vary.

\section{Discussion and conclusions}\label{sec:discussion}

In this analysis, we asked whether tipping points that vary widely across parameter space can be forecast from a state before tipping. We found that, when expressed through the flux balance, both the collapse and recovery tipping points can be forecast from an ON-branch reference state across the simulated parameter ensemble (Fig.~\ref{fig5}). Along each simulated freshwater bifurcation, the forcing is balanced by dissipative and advective salt transport, $F=J_{\rm diss}+J_{\rm adv}=G(1+q^2)$. As the freshwater forcing $F$ increases along the ON branch, the dissipative transport $J_{\rm diss}=G$ increases with the salinity gradient, while the transport efficiency $q^2=J_{\rm adv}/J_{\rm diss}$ decreases as the circulation weakens. The collapse tipping point occurs where this decrease in transport efficiency reduces the advective salt transport $J_{\rm adv}=Gq^2$ enough to cancel the increase in dissipative transport ($\dd J_{\rm adv}=-\dd J_{\rm diss}$), so the ON state cannot balance any larger forcing. The same condition sets the recovery tipping point. The fold and cusp constraints (section~\ref{sec:constraints}) show that tipping does not require an abrupt change in the transport response, only that $q(G)$ decreases fast enough as $G$ increases, so a smooth $q(G)$ can produce both folds and the cusp. Our simulations support this picture, with $G$ increasing monotonically through both folds and $q(G)$ decreasing smoothly (Fig.~\ref{fig3}). Forecasting a tipping point then only requires approximating this smooth response from states before tipping, while the flux balance determines where the branch folds. Across the parameter ensemble, changing the temperature contrast, restoring, or mixing changes $q(G)$ widely, but not the flux balance that turns $q(G)$ into folds (Fig.~\ref{fig6}). Thus, although the tipping thresholds and the underlying circulation and tracer fields change substantially across parameters, the thresholds are organized by the flux balance, allowing them to be forecast. Because the flux balance and its fold and cusp constraints require no closure for the circulation, similar forecasts may be possible in more complex models such as GCMs, although whether $q(G)$ remains smooth through the folds in these models must still be tested.

Current approaches to anticipating thermohaline tipping work primarily through the overturning strength $\Psi$ or its proxies, which lack a closed connection to the forcing $F$ (Part~I). As a result, these approaches must either supply a relation between $\Psi$ and $F$, as in box models, or follow $\Psi$ toward the fold, as in hysteresis experiments and statistical early-warning indicators. Box models supply this relation by prescribing how the circulation depends on density differences and how it transports heat and salt between discrete ocean regions, so their tipping thresholds depend on these prescribed relations and on how they are calibrated \citep[e.g.,][]{Wood2019}. The flux balance closure is similarly low order, but it never requires specifying the circulation: $G$ and $q$ are defined directly from the realized and conductive tracer fields, and only the transport response $q(G)$ is approximated, with its form constrained at the folds and cusp. Compared with hysteresis experiments, which must first collapse the circulation and then slowly reverse the forcing to find the recovery tipping point, the flux-balance-based forecasts locate both tipping points from ON-branch states, although the recovery forecasts carry larger errors (section~\ref{sec:prediction_tests}). Like statistical approaches that project tipping from pre-tipping trends \citep{DitlevsenDitlevsen2023}, our forecasting methods also extrapolate from states before tipping. However, here the extrapolation is constrained through the system's thermohaline dynamics rather than generic normal-form saddle-node bifurcation arguments. The physics-based indicator $F_{\rm ov}$, the overturning freshwater flux through the South Atlantic boundary, derived from freshwater conservation in the Atlantic basin, is the closest early-warning indicator to our flux-balance approach. This indicator is identified as a proxy for the onset of bistability \citep{deVriesWeber2005,Dijkstra2007}, similar to the conductive forcing scale $F_c$, which sets the forcing scale at which bistability begins, and the criterion $q_0>e$, which indicates whether bistability exists. However, in addition to suggesting the recovery threshold and the onset of bistability, the flux balance forecasts go further by locating the collapse tipping point before it is reached.

The flux balance and its fold and cusp constraints follow from local tracer conservation at steady state [Eq.~\eqref{eq: local flux balance}], whereas the forecasts rely on the exponential closure approximation for $q(G)$ and, for the global forecast, the cusp anchor ($F_\star\simeq F_c$, $q_\star\simeq1$) and the shared tangent intercept approximations. We developed these closures with the simulations in view, although they contain no parameters fitted to the simulated folds. These closure approximations and resulting forecasts have been tested across a range of parameters in a three-dimensional rotating-basin model, whose assumptions are discussed in Part~I. For hosing experiments with a localized freshwater anomaly, the conductive pattern changes along each branch. Part~I (appendix~B) gives a passive-tracer form of the flux balance that keeps this pattern fixed and in which the closures can be posed, but whether they hold in such experiments remains to be tested. The flux balance and its forecasts require the realized three-dimensional temperature and salinity fields, their conductive reference fields, and an equilibrium reference state (and, for the local method, its response to a small change in forcing). By contrast, statistical indicators such as critical slowing down (CSD) can be estimated from a suitable time series \citep{Scheffer2009,Boers2021}. However, CSD relies on the time series coming from a variable that projects onto the critical mode of the system that loses stability at the fold, which is generally not known in advance \citep{HeldKleinen2004,Weinans2019}. Finally, we note that this predictive framework concerns equilibrium tipping thresholds. For a specified, slowly varying forcing history, these thresholds also provide approximate transition times, assuming the circulation follows a stable equilibrium branch until the fold. Determining the stability of that branch \citep{JacksonWood2018}, transient delays \citep{Ritchie2021}, rate- or noise-induced tipping \citep{Ashwin2012,LohmannDitlevsen2021,Soons2025}, and transitions through other instabilities \citep{Alkhayuon2019} requires additional dynamical analysis.

Together, Parts~I and~II of this work connect the familiar thermohaline bifurcation structure seen across the box-model-to-GCM hierarchy to basin-scale transport measures derived from the continuous equations. Part~I uses the basin-scale flux balance to explain how circulation states are sustained by advective and dissipative transport, and to relate the onset of bistability to the conductive forcing scale. Here, we show that the same balance, together with its constraints at folds and cusps, and the resulting approximation for the transport response $q(G)$, allows both collapse and recovery tipping points to be forecast from states before tipping in our simulations. Applying these forecasts to GCMs first requires constructing the flux balance variables from the model fields. Obtaining the conductive fields in GCMs may be nontrivial and require approximating surface forcing profiles \citep[Part~I;][]{RahmstorfWillebrand1995,Vanderborght2025} and eddy mixing effects \citep{Griffies2000}. When using time-averaged fields, transport by correlated velocity and tracer fluctuations, and dissipation associated with tracer fluctuations, must also be accounted for. After the flux balance variables are adequately established, existing hosing experiments provide a way to test the flux balance framework and the diagnosed transport response $q(G)$, and to determine whether the closures used here remain useful \citep{Jackson2023,vanWestenDijkstra2023,vanWesten2024}. A different model may require a different approximation for $q(G)$. Although applying this framework to GCMs will require further work, the results presented here suggest that the basin-scale flux balance could help us better understand thermohaline dynamics in these complex models and possibly forecast tipping points without the excessive computational effort needed to resolve a full bifurcation simulation \citep[e.g.,][]{vanWestenDijkstra2023,vanWesten2024}. Thus, this framework takes a step toward closing the gap between low-order box-model insight and the spatially resolved physics of GCMs, both conceptually, by interpreting thermohaline bifurcations through basin-scale transport (Part~I), and practically, by forecasting tipping points from states before tipping.

\acknowledgments
The authors would like to acknowledge funding support from the National Science Foundation (NSF) under award OCE 2343203.

\availstatement
Model code and output will be made available upon publication.

\bibliographystyle{ametsocV6}
\bibliography{references}

\end{document}